\documentclass[conference,letterpaper]{IEEEtran}
\usepackage[T1]{fontenc}
\usepackage[utf8]{inputenc}
\usepackage{notation}
\usepackage{graphicx}
\usepackage{cite,url}
\newtheorem{definition}{Definition}
\newtheorem{theorem}{Theorem}
\newtheorem{lemma}{Lemma}
\newtheorem{proposition}{Proposition}
\newtheorem{remark}{Remark}
\begin{document}
\title{\huge Error Exponents for Classical--Quantum Channels\\
via the Cost-Constrained Petz--Augustin Capacity}
\author{%
  \IEEEauthorblockN{Gonzalo Vazquez-Vilar\textsuperscript{$\dagger$}}\\
    \IEEEauthorblockA{Universidad Carlos III de Madrid, Spain\\
              Email: gvazquez@ieee.org}}

\maketitle%
\pagestyle{plain}
\thispagestyle{plain}
\begingroup\renewcommand\thefootnote{$\dagger$}
\footnotetext{G. Vazquez-Vilar is also with the Gregorio Mara\~n\'on Health Research Institute, Madrid, Spain. 
This work was funded in part by the Spanish Ministerio de Ciencia, Innovaci\'on y Universidades under Grant PID2024-159557OB-C21 (MICIU/AEI/10.13039/501100011033 and ERDF/EU), and by the Comunidad de Madrid under Grant IDEA-CM (TEC-2024/COM-89).}
\endgroup

\begin{abstract}
We derive both random-coding and sphere-packing bounds for memoryless
classical--quantum channels under average and maximal input cost
constraints. The optimality conditions for the cost-constrained Petz--Augustin capacity identify the exponential tilt used in random coding and bound the divergence of each codeword from an auxiliary state in the converse. For a range of rates below capacity, the two bounds coincide,
establishing the exact reliability function under both cost constraints and show that relaxing a maximal to an average cost constraint yields no improvement in the
error exponent.
\end{abstract}

\section{Introduction}\label{sec:intro}
The exponential decay of the error probability with the
blocklength is one of the fundamental problems in channel
coding. For rates below capacity, lower and upper bounds on
the reliability function are typically obtained by random
coding and sphere packing, respectively. In many communication
systems, the channel input is subject to an additive
cost constraint such as a limit on the energy per codeword.

For classical memoryless channels, Gallager~\cite[Sec.~7.3]{gallager}
derived a cost-constrained random-coding bound by conditioning on the codeword cost.
For symmetric channels, a hypothesis testing argument yields the cost-constrained sphere-packing bound~\cite{costsp}.\footnote{As
noted in~\cite[Sec.~1]{nakmemoryless}, the minimax step
in~\cite[Eq.~(26)]{costsp} fails for general channels as different codewords may require different auxiliary distributions.} Nakibo{\u g}lu derived both directions under additive cost constraints using Augustin information~\cite{nakcenter,nakmemoryless}.

For classical--quantum (cq) channels with no constraints, Dalai~\cite{dalai2013lower} established the converse sphere-packing exponent.
Renes~\cite{renes2025tight} and Li and Yang~\cite{liyang2025reliability} obtained the corresponding random-coding achievability bound for general output states. A more direct derivation of the random-coding exponent was subsequently
given by Cheng and Liu~\cite{packing}.

Holevo characterized the capacity
of cq channels under additive cost constraints~\cite{holevo1998coding}.
Holevo, Sohma, and Hirota subsequently
derived a random-coding bound for pure output states and conjectured
an extension to mixed output states~\cite{holevo2000constrained}.
A general one-shot random-coding bound applicable to cost constraints is given in~\cite[Th.~4.1]{packing}.
Mahmood, Wagner, and Wilde recently established
the second-order asymptotics under mean and variance
cost constraints~\cite{mww}. 

An alternative approach 
to analyzing cost constraints
is to consider constant-composition codes.
For this code ensemble, Cheng and Liu~\cite[Th.~4.3]{packing} and Dalai
and Winter~\cite[Th.~1]{dw} derived the random-coding and
sphere-packing exponents, respectively. Since all codewords have the same cost, one can optimize the code ensemble over feasible compositions to obtain the corresponding exponents under a cost constraint.

In this work, we seek a derivation of both direct and converse  exponents under maximal and average input cost constraints without fixing the composition of the codewords.
For finite-input, finite-dimensional memoryless cq channels with
possibly mixed output states, we obtain both bounds from the
optimality conditions for the cost-constrained Petz--Augustin
capacity $\CA(\Gamma)$ (see Section~\ref{sec:capacity} for formal definition).

To obtain the achievable error exponent, we condition a product distribution on an interval of admissible costs. An exponential bound on its indicator
factors across channel uses. Equality in the optimality conditions
on the support of a maximizing input distribution identifies the
tilt that yields the random-coding exponent under maximal cost
(Theorem~\ref{thm:rc-exponent}).

For the converse, the same cost multiplier bounds the divergence
of every codeword in terms of its cost. We refine Dalai's binary
hypothesis testing bound~\cite[Th.~4]{dalai2013lower} and group
codewords by R\'enyi order. Using a common auxiliary state within
each group yields the sphere-packing bound under average cost for
possibly stochastic encoders (Theorem~\ref{thm:sp}).

Under either cost constraint, the two bounds are given by the
supremum of the function $\frac{1-s}{s}(\CA(\Gamma)-R)$ over
$\frac12\le s<1$ for random coding and $0<s<1$ for sphere packing. We establish the reliability function under both cost constraints
for rates  $\CA[1/2](\Gamma)\le R < C(\Gamma)$, where
$C(\Gamma)=\lim_{s\uparrow1}\CA(\Gamma)$ is the constrained Holevo capacity.

\subsection{Notation}\label{sec:notation}
We write $\Pc(\Xc)$ for the set of probability distributions on
a finite alphabet $\Xc$. Bold letters denote sequences, as in
$\x=(x_1,\ldots,x_n)$ and $\X=(X_1,\ldots,X_n)$.
We use lowercase Greek letters for density operators and uppercase
Greek letters for operators that need not have unit trace.
For a Hermitian operator $A$, we write $A\succeq 0$ and $A\succ 0$
if $A$ is positive semidefinite and positive definite, respectively.
We denote the identity operator by $\Id$ and the indicator of an
event $E$ by $\ind\{E\}$.
All logarithms are natural, so rates and exponents are in nats.
Throughout, we omit terms of zero weight, with $0\cdot\infty=0$.

\newpage
\section{Channel Model and Cost Constraints}\label{sec:model}
Let $\Xc$ be a finite input alphabet and $\Hc$
be a Hilbert space of finite dimension $d$. A classical--quantum (cq)
channel assigns a density operator $\rho_x$ on $\Hc$ to each input $x\in\Xc$.

In constrained channel coding, we wish to transmit a uniformly distributed message $M\in\{1,\ldots,\Msf\}$ over $n$ uses of the channel. For $n$ independent uses, the input
$\x=(x_1,\ldots,x_n)$ produces the output state
\begin{equation}
 \brho_{\x}\triangleq \rho_{x_1}\otimes\cdots\otimes \rho_{x_n}
 \ \text{on }\bHc\triangleq \Hc^{\otimes n}.
\end{equation}
An $(n,\Msf)$ code $\Cc$ consists of a possibly stochastic encoder
$p(\x|m)\triangleq \Pr\{\X=\x\mid M=m\}$ and a decoding POVM
$\{\Pi_m\}_{m=1}^{\Msf}$ on $\bHc$. Hence, $\Pi_m\succeq0$ and $\sum_m\Pi_m=\Id$.
The induced input marginal and the average decoding error are, respectively,
\begin{align}
 \PXC(\x)&\triangleq \frac1{\Msf}\sum_{m=1}^{\Msf} p(\x|m),\\
 \Pe(\Cc)&\triangleq 1-\frac1{\Msf}\sum_{m,\x}p(\x|m)
                  \Tr[\brho_{\x}\Pi_m].\label{eq:error}
\end{align}
We consider a cost function $c:\Xc\to[0,\infty)$, and write
\begin{equation}
 c_n(\x)\triangleq \frac1n\sum_{i=1}^n c(x_i),\qquad
 c_{\min}\triangleq \min_x c(x).
\end{equation}
Fix a budget $\Gamma\ge c_{\min}$. The \emph{average cost constraint} is
\begin{equation}
 \E_{\PXC}[c_n(\X)]\le\Gamma.\label{eq:average-cost}
\end{equation}
The \emph{maximal cost constraint} is the almost-sure requirement
\begin{equation}
 \PXC\{\x:c_n(\x)\le\Gamma\}=1.\label{eq:max-cost}
\end{equation}
Thus every word used with positive probability has cost at most $\Gamma$. Consequently, the maximal cost constraint
implies the average cost constraint, but the converse need
not hold.

Throughout, the error criterion is the average decoding error defined in~\eqref{eq:error}.
For $\tau\in\{\mathrm{avg},\mathrm{max}\}$, let
$\epsilon_\tau^*(n,\Msf,\Gamma)$ be the infimum of~\eqref{eq:error}
over $(n,\Msf)$ codes satisfying constraint $\tau$.
The corresponding reliability exponent is defined as
\begin{equation}
 E_\tau(R,\Gamma)\triangleq \liminf_{n\to\infty}
 -\frac1n\log\epsilon_\tau^*(n,\lceil e^{nR}\rceil,\Gamma).
 \label{eq:operational-exponent}
\end{equation}
Since maximal cost implies average cost, it follows that
\begin{equation}
 \epsilon_{\mathrm{avg}}^*\le\epsilon_{\mathrm{max}}^*,\qquad
 \Eavg(R,\Gamma)\ge \Emax(R,\Gamma).\label{eq:inclusion}
\end{equation}
For $\Gamma<c_{\min}$ no code is feasible. At $\Gamma=c_{\min}$ both constraints restrict $\Xc$ to $\Xc_{\min} =\{x:c(x)=c_{\min}\}$,
and we shall use this restricted alphabet throughout.

\section{Cost-Constrained Petz--Augustin Capacity}\label{sec:capacity}

Let the average cost of an input distribution $P\in\Pc(\Xc)$ be
\begin{align}
 \bar{c}(P)&\triangleq \sum\nolimits_xP(x)c(x).
 \label{eq:avg-cost-def}
\end{align}
Accordingly, the set of feasible input distributions is
\begin{align}
 \Pc_\Gamma&\triangleq \bigl \{P\in\Pc(\Xc):\bar{c}(P)\le\Gamma \bigr\}.
 \label{eq:feasible-inputs}
\end{align}

\subsection{Petz--R\'enyi and Petz--Augustin information}

\noindent
For $0\!<\!s\!<\!1$, the Petz--R\'enyi divergence between $\rho$ and $\omega$ is
\begin{equation}
 D_s(\rho\|\omega)\triangleq\frac{1}{s-1}\log\Tr\bigl[\rho^s \omega^{1-s}\bigr].
 \label{eq:petz}
\end{equation}
We take $D_s(\rho\|\omega)=+\infty$ for orthogonal supports.
An input law $P$ and the channel $x\mapsto\rho_x$ induce the joint state
\begin{equation}
 \rho_{XB}\triangleq \sum\nolimits_xP(x)|x\rangle\langle x|_X\otimes\rho_x,
 \quad \rho_X\triangleq\Tr_B[\rho_{XB}],
\end{equation}
where $X$ is the classical input register and $B$ is the quantum output system with Hilbert space $\Hc$.
Throughout this section, $\omega$ ranges over density operators on $\Hc$.
The following two information measures~\cite{cgh} may yield different capacities under a cost constraint:

\begin{definition}
\label{def:renyi}
The \emph{Petz--R\'enyi information} of order $s$ is
\begin{align}
 \IRen(P)\triangleq \min_\omega D_s(\rho_{XB}\|\rho_X\otimes\omega),\quad 0<s<1.
 \label{eq:renyi-capacity}
\end{align}
\end{definition}

\begin{definition}
\label{def:augustin}
The \emph{Petz--Augustin information} of order $s$ is
\begin{equation}
 \IA(P)\triangleq \min_{\omega}\sum\nolimits_x P(x)D_s(\rho_x\|\omega),\quad 0<s<1.
 \label{eq:aug}
\end{equation}
A minimizing state $\omega$ in~\eqref{eq:aug} is called an \emph{Augustin mean} for~$P$.
\end{definition}
At order one, replacing $D_s$ by quantum relative entropy in
either definition gives the Holevo information $\chi(P)$~\cite{mww}.
However, for $0<s<1$, by the block structure of $\rho_{XB}$ and Jensen's inequality, it follows that
\begin{align}
 D_s(\rho_{XB}\|\rho_X\otimes\omega)
 &=\frac{1}{s-1}\log\sum\nolimits_xP(x)\Tr[\rho_x^s\omega^{1-s}]\\
 &\le\sum\nolimits_xP(x)D_s(\rho_x\|\omega).
 \label{eq:divergence-gap}
\end{align}
Thus, minimizing over $\omega$ gives $\IRen(P)\le\IA(P)$ in general.
As observed by Cheng and Liu~\cite[Remark~4.6]{packing}, maximizing
over \emph{all} input distributions gives
\begin{equation}
\!\max_{P\in\Pc(\Xc)}\!\IRen(P)
 =\!\max_{P\in\Pc(\Xc)}\!\IA(P)
 =\min_\omega\max_{x\in\Xc}D_s(\rho_x\|\omega).
 \label{eq:unconstrained-radius}
\end{equation}
Under a cost constraint, however, the two maxima can differ and the pointwise inequality \eqref{eq:divergence-gap} implies that
\begin{equation}
\CRen(\Gamma)\triangleq\max_{P\in\Pc_\Gamma}\IRen(P)
 \,\le\,\max_{P\in\Pc_\Gamma}\IA(P) \,\triangleq\, \CA(\Gamma).
 \label{eq:capacity-gap}
\end{equation}
We refer to the right-hand side of~\eqref{eq:capacity-gap} as the \emph{cost-constrained Petz--Augustin capacity}. As $s\uparrow 1$, both sides of~\eqref{eq:capacity-gap} converge to the \emph{constrained Holevo capacity} $C(\Gamma)\!\triangleq\!\max_{P\in\Pc_\Gamma}\chi(P)$.


\smallskip
\begin{proposition}[Optimality conditions]
\label{prop:optimality}
For $0<s<1$ and $\Gamma\ge c_{\min}$, let $P_s^\star$ attain 
$\CA(\Gamma)$, i.e., maximize $\IA(P)$ over~$\Pc_\Gamma$.
Then there exist an Augustin mean $\omega_s^\star$ and a multiplier $\lambda_s^\star\ge0$
such that, for every $x\in\Xc$,
\begin{equation}
 D_s(\rho_x\|\omega_s^\star)
 \le \CA(\Gamma)+\lambda_s^\star\bigl(c(x)-\Gamma\bigr),
 \label{eq:kkt}
\end{equation}
with equality whenever $P_s^\star(x)\!>\!0$. Moreover,
\begin{equation}
 \lambda_s^\star\bigl(\bar{c}(P_s^\star)-\Gamma\bigr)=0,
 \label{eq:slack}
\end{equation}
and the Augustin mean $\omega_s^\star$ satisfies the fixed-point identity
\begin{equation}
 (\omega_s^\star)^s
 =\sum\nolimits_x P_s^\star(x)e^{(1-s)D_s(\rho_x\|\omega_s^\star)}\rho_x^s.
 \label{eq:aug-fixed-point}
\end{equation}
The Augustin mean $\omega_s^\star$ is unique, common to all maximizing input distributions, and continuous in $s$ on $(0,1)$ for fixed~$\Gamma$.
\end{proposition}
\begin{IEEEproof}
The proof is given in Appendix~\ref{app:optimality}.
\end{IEEEproof}
\newpage
The optimality conditions in~\eqref{eq:kkt} and~\eqref{eq:slack} are the
order-$s$ counterparts of those for the
cost-constrained Holevo capacity~\cite[Prop.~1]{mww} (see~\cite[Ths.~2 and~3]{costsp} for classical channels).
For random coding, equality in~\eqref{eq:kkt} on the support of
$P_s^\star$ allows us to express the weights in~\eqref{eq:aug-fixed-point}
in terms of the symbol costs. For the converse, the inequality
holds for every input symbol, so we can bound the divergence of
each codeword in terms of its cost, regardless of its composition.


\section{Random Coding under a Cost Constraint}\label{sec:random}

We derive an achievable error exponent under the maximal cost constraint, and hence also under the average cost constraint. To this end, we use the following random-coding bound due to Cheng and Liu~\cite{packing,chengliu}:
\begin{lemma}[Random coding]\label{lem:ensemble}
Let $Q_n$ be an arbitrary distribution on $\Xc^n$.
Draw the codewords $\X_1,\ldots,\X_{\Msf}$ independently
with law $Q_n$. For $\tfrac12\le s<1$, let
\begin{align}
k_s\triangleq\Bigl(\frac{1-s}{s}\Bigr)^{\frac{1-s}{s}}
\Bigl(\frac{2s-1}{s}\Bigr)^{\frac{2s-1}{s}}\!,
 \label{eq:ks-def}
\end{align}
where $k_{1/2}=1$ by continuity.
Then, for any $\Msf\ge2$ and $\tfrac12\le s<1$, there is a decoder for which
\begin{align}
 \E_{\Cc}\bigl[\Pe(\Cc)\bigr]
 &\,\le\, k_s(\Msf\!-\!1)^\frac{1-s}{s}\Tr\biggl[\left(\sum\nolimits_{\x}\!Q_n(\x)\brho_{\x}^s\right)^{\frac1s}\biggr].\label{eq:ensemble}
\end{align}
\end{lemma}
\begin{IEEEproof}
Follow the proof of~\cite[Th.~3.2]{packing},
applying the sharper inequality~\cite[Prop.~5]{chengliu} to the tilted pretty-good measurement decoder.
\end{IEEEproof}

\subsection{Cost-constrained ensemble}
In Lemma~\ref{lem:ensemble}, $Q_n$ need not be a product distribution.
Following Holevo, Sohma,
and Hirota~\cite[Sec.~2]{holevo2000constrained}, we condition a
product distribution on an interval of admissible costs.
For $P\in\Pc_\Gamma$, we let $Q_n$ be the distribution induced by
$P^{\otimes n}$ conditioned on the event
\begin{align}
 \bar{c}(P)-\delta_n\le c_n(\X)\le\Gamma,
\end{align}
where we will choose a sequence $\delta_n\to0$ and $\sqrt{n}\delta_n\to\infty$ as $n\to\infty$.
The upper bound ensures that every codeword satisfies the cost
constraint. The lower bound allows us to upper bound the indicator
of the conditioning event by a product of exponential weights with
a nonnegative cost multiplier, consistently with the optimality
conditions in Proposition~\ref{prop:optimality}.

\begin{theorem}[Achievability]\label{thm:rc-exponent}
For $R>0$ and $\Gamma\ge c_{\min}$,
\begin{align}
 \Eavg(R,\Gamma)& \,\ge\, \Emax(R,\Gamma) \,\ge\, \Er(R,\Gamma),
 \label{eq:rc-exponent}
\end{align}
where the \textit{cost-constrained random-coding exponent} is
\begin{equation}
 \Er(R,\Gamma)\triangleq\sup_{\frac12\le s<1}
 \frac{1-s}{s}\big(\CA(\Gamma)-R\big).
 \label{eq:Er-def}
\end{equation}
\end{theorem}
\begin{IEEEproof}
Fix $\frac12\le s<1$ and $P\in\Pc_\Gamma$. For $\delta_n=n^{-1/3}$, let
\begin{equation}
 \Ac_n\triangleq \bigl\{\x:\bar{c}(P)-\delta_n\le c_n(\x)\le\Gamma\bigr\}
 \label{eq:cost-interval}
\end{equation}
and write $\nu_n\triangleq P^{\otimes n}(\Ac_n)$. Since $\sqrt n\delta_n\to\infty$,
Chebyshev's inequality gives $\nu_n\to1$ if $\bar{c}(P)<\Gamma$.
If $\bar{c}(P)=\Gamma$, the central limit theorem gives $\nu_n\to \frac12$ unless
$c(X)$ is constant almost surely, in which case $\nu_n=1$.
Thus $\log\nu_n=o(n)$, and for all sufficiently large $n$, we apply Lemma~\ref{lem:ensemble} with
\begin{align}
 Q_n(\x)\triangleq \nu_n^{-1}P^{\otimes n}(\x)\ind\{\x\in\Ac_n\}.
\end{align}

For any $\x\in\Xc^n$ and $\lambda \geq 0$, we have
\begin{align}
 \ind\{\x\in\Ac_n\}
 &\le\ind\{c_n(\x)\ge\bar{c}(P)-\delta_n\}\notag\\
 &\le e^{n(1-s)\lambda(c_n(\x)-\bar{c}(P)+\delta_n)}\notag\\
 &=e^{n(1-s)\lambda\delta_n}
 \prod_{i=1}^n e^{(1-s)\lambda(c(x_i)-\bar{c}(P))}.
 \label{eqn:classical-chernoff-scalar}
\end{align}
Using~\eqref{eqn:classical-chernoff-scalar} in the sum
in~\eqref{eq:ensemble} and factoring the sum over the $n$
input symbols, we obtain
\begin{equation}
 \sum\nolimits_{\x}\!Q_n(\x)\brho_{\x}^s
 \,\preceq\,\frac{e^{n(1-s)\lambda\delta_n}}{\nu_n}
 \Theta_s(P,\lambda)^{\otimes n},
 \label{eq:product-tilt}
\end{equation}
where
\begin{equation}
 \Theta_s(P,\lambda)\triangleq
 \sum\nolimits_x P(x)e^{(1-s)\lambda(c(x)-\bar{c}(P))}\rho_x^s.
 \label{eq:theta}
\end{equation}
By eigenvalue monotonicity and multiplicativity of the trace,
Lemma~\ref{lem:ensemble} yields a maximal-cost code satisfying
\begin{equation}
 \Pe(\Cc) \le k_s(\Msf-1)^{\frac{1-s}{s}}\nu_n^{-1/s}
 e^{n\frac{1-s}{s}\lambda\delta_n}
 \left(\Tr\big[\Theta_s(P,\lambda)^{\frac1s}\big]\right)^n\!.
 \label{eq:rc-trace}
\end{equation}
To evaluate the trace in~\eqref{eq:rc-trace}, choose $P=P_s^\star$
and $\lambda=\lambda_s^\star$ as in Proposition~\ref{prop:optimality}.
By the fixed-point identity~\eqref{eq:aug-fixed-point}, we have
\begin{align}
 (\omega_s^\star)^s
 &=\sum_x P_s^\star(x)e^{(1-s)D_s(\rho_x\|\omega_s^\star)}\rho_x^s
 \label{eq:rc-fixed-point}\\
 &=e^{(1-s)\CA(\Gamma)}
 \sum_x P_s^\star(x)e^{(1-s)\lambda_s^\star(c(x)-\Gamma)}\rho_x^s
 \label{eq:rc-support}\\
 &=e^{(1-s)\CA(\Gamma)}
 \Theta_s(P_s^\star,\lambda_s^\star),
 \label{eq:rc-center}
\end{align}
where~\eqref{eq:rc-support} follows from the equality in~\eqref{eq:kkt} on the support of $P_s^\star$, and \eqref{eq:rc-center} follows from complementary slackness~\eqref{eq:slack}.
Taking the $1/s$-th power and the trace, and using $\Tr[\omega_s^\star]=1$,
we obtain
\begin{equation}
 \Tr\big[\Theta_s(P_s^\star,\lambda_s^\star)^{\frac1s}\big]
 =e^{-\frac{1-s}{s}\CA(\Gamma)}.
 \label{eq:optimal-trace}
\end{equation}
Set $\Msf=\lceil e^{nR}\rceil$ and use~\eqref{eq:optimal-trace}
in~\eqref{eq:rc-trace}. Since $\log\nu_n=o(n)$ and $\delta_n\to0$,
letting $n\to\infty$ gives
\begin{equation}
 \Emax(R,\Gamma)\ge\frac{1-s}{s}\bigl(\CA(\Gamma)-R\bigr).
\end{equation}
Taking the supremum over $\frac12\!\le\!s<1$ and using~\eqref{eq:inclusion} yields~\eqref{eq:rc-exponent}.
\end{IEEEproof}

\begin{remark}
Let $\mu(P,r,\eta)$ denote the quantum Gallager function in the
random-coding bound conjectured in~\cite[Eq.~(10)]{holevo2000constrained}.
For $\tfrac12\le s<1$, set $r=(1-s)/s$.
For any $P\in\Pc_\Gamma$ and $\eta\ge0$ satisfying complementary
slackness $\eta(\bar c(P)-\Gamma)=0$, H\"older's and Jensen's
inequalities give
\begin{align}
 \mu(P,r,\eta)&\le r\IA(P)\le r\CA(\Gamma).
\end{align}
By~\eqref{eq:slack}, \eqref{eq:theta}, and~\eqref{eq:optimal-trace},
equality holds throughout for $P=P_s^\star$ and
$\eta=(1-s)\lambda_s^\star$. 
Thus, restricting the optimization in
\cite[Eq.~(14)]{holevo2000constrained} to pairs $(P,\eta)$
satisfying complementary slackness yields precisely
the random-coding exponent in~\eqref{eq:Er-def}.
\end{remark}
%

\newpage
\section{Cost-Constrained Sphere Packing}\label{sec:sp}
While achievability under maximal cost immediately implies
achievability under average cost, the converse requires
additional care, since individual codewords may exceed the
prescribed cost. We establish the sphere-packing bound under
average cost by applying a binary hypothesis testing bound
to finitely many groups of codewords. Then, the resulting bound
also holds under maximal cost.

\subsection{Binary quantum hypothesis testing}\label{sec:sp-testing}
Consider two density operators $\rho$ and $\omega$ with nonorthogonal
supports. For a test $0\preceq\Pi\preceq\Id$, the type-I and
type-II error probabilities are, respectively,
\begin{equation}
 \alpha\triangleq \Tr[\rho(\Id\!-\!\Pi)],\qquad \beta\triangleq \Tr[\omega\Pi].
 \label{eq:test-errors}
\end{equation}
For $0<s<1$, let
\begin{equation}
 \psi(s)\triangleq\log\Tr[\rho^s\omega^{1-s}],
 \label{eq:test-psi}
\end{equation}
which is smooth and convex, and hence $\psi''(s)\ge0$. 
Define
\begin{align}
 a(s)\triangleq(s\!-\!1)\psi'(s)-\psi(s),\quad
 b(s)\triangleq s\psi'(s)-\psi(s).\label{eq:test-ab}
\end{align}
By convexity and $\psi(0+),\psi(1-)\le0$, both
$a(s)$ and $b(s)$ are nonnegative. By~\eqref{eq:petz} and~\eqref{eq:test-ab}, it follows that
\begin{equation}
 a(s)=\frac{1-s}{s}\bigl(D_s(\rho\|\omega)-b(s)\bigr).
 \label{eq:tilt-id}
\end{equation}
The following result provides a lower bound on a weighted
sum of the type-I and type-II error probabilities.
It refines Dalai's bound~\cite[Th.~4]{dalai2013lower}
by improving both the prefactor and the coefficient of
$\sqrt{\psi''(s)}$ in the exponent.
\begin{lemma}[Hypothesis testing converse]\label{lem:test}
For any $0<s<1$ and every test $\Pi$, we have
\begin{equation}
 \alpha e^{a(s)} + \beta e^{b(s)}
 \;\ge\; \frac12\exp\!\left\{-\frac12\sqrt{\psi''(s)}\right\}.
 \label{eq:test}
\end{equation}
\end{lemma}
\begin{IEEEproof}
See Appendix~\ref{app:test}.
\end{IEEEproof}

\subsection{Choice of the auxiliary states}
For a transmitted codeword $\x$ and decoding operator $\Pi_m$,
we apply Lemma~\ref{lem:test} to a test between the states $\brho_{\x}$ and
$(\omega_s^\star)^{\otimes n}$.
For each $x\in\Xc$, define
$\psi_x(t,\omega)\triangleq\log\Tr[\rho_x^t\omega^{1-t}]$.
Let $a_x(s)$ and $b_x(s)$ be the quantities in~\eqref{eq:test-ab} for the pair $(\rho_x,\omega_s^\star)$, with $\psi(t)\equiv\psi_x(t,\omega_s^\star)$ and $\omega_s^\star$
held fixed when taking derivatives. From~\eqref{eq:kkt} and~\eqref{eq:tilt-id},
\begin{align}
 a_x(s)
 &=\frac{1-s}{s}\bigl(D_s(\rho_x\|\omega_s^\star)-b_x(s)\bigr)\notag\\
 &\le\frac{1-s}{s}\Bigl(\CA(\Gamma)-b_x(s)
              +\lambda_s^\star\bigl(c(x)-\Gamma\bigr)\Bigr).
 \label{eq:ax-letter}
\end{align}
For a codeword $\x=(x_1,\ldots,x_n)$, let
\begin{align}
 a_{\x}(s)\triangleq\frac1n\sum_{i=1}^n a_{x_i}(s),\qquad
 b_{\x}(s)\triangleq\frac1n\sum_{i=1}^n b_{x_i}(s).
 \label{eq:codeword-ab}
\end{align}
Averaging~\eqref{eq:ax-letter} over the $n$ positions gives
\begin{equation}
 a_{\x}(s)\le\frac{1-s}{s}\Bigl(\CA(\Gamma)-b_{\x}(s)
               +\lambda_s^\star\bigl(c_n(\x)-\Gamma\bigr)\Bigr).
 \label{eq:ax}
\end{equation}

\subsection{Choice of the R\'enyi orders}
In~\eqref{eq:ax}, we seek an $s$ with $b_{\x}(s)$ close to $R$
from below. 
To control the average type-II error, we adapt the grouping argument by Nakibo{\u g}lu~\cite[Proof of Lemma~9]{nakmemoryless}
and choose $s$ from a finite grid independent of~$n$. Recall that
\begin{equation}
 R_\infty(\Gamma)=\lim_{s\downarrow0}\CA(\Gamma),
 \label{eq:threshold}
\end{equation}
where the limit exists since $\CA(\Gamma)$ is nondecreasing
in $s$ and bounded between zero and $\log d$.
We consider the set
\begin{equation}
 \mathcal B_n\triangleq\bigl\{\x\in\Xc^n:c_n(\x)\le\Gamma+\tfrac1n\bigr\}.
 \label{eq:sp-words}
\end{equation}
Under the average cost constraint, allowing an excess cost of
$1/n$ per channel use ensures, by Markov's inequality, that
$\Pr\{\X\in\mathcal B_n\}\ge
\bigl(1+n(\Gamma-c_{\min})\bigr)^{-1}\triangleq\gamma_n$.
Thus, restricting the converse to $\mathcal B_n$ incurs at most
a polynomial loss.

\begin{lemma}[Set of R\'enyi orders]\label{lem:grid}
For every $R>R_\infty(\Gamma)$ and $\varepsilon>0$,
there exist $\delta>0$ and a finite set of orders
$\Sc\subset(0,1)$, both independent of $n$, such that,
for all sufficiently large $n$ and every $\x\in\mathcal B_n$,
there exists an $s\in\Sc$ satisfying
\begin{align}
 a_{\x}(s)&\le
 \frac{1-s}{s}\bigl(\CA(\Gamma)-R\bigr)+\varepsilon,
 \label{eq:grid-a}\\
 b_{\x}(s)&\le R-\delta.
 \label{eq:grid-b}
\end{align}
\end{lemma}
\begin{IEEEproof}
See Appendix~\ref{app:grid}.
\end{IEEEproof}

Let $\Sc=\{s_1,\ldots,s_L\}$ satisfy the conditions in Lemma~\ref{lem:grid}. For each $\x\in\mathcal B_n$, choose one order $s(\x)$ such that~\eqref{eq:grid-a}
and~\eqref{eq:grid-b} hold. This partitions $\mathcal B_n$ into
\begin{equation}
 \mathcal B_{n,j}\triangleq\{\x\in\mathcal B_n:s(\x)=s_j\},
 \qquad j=1,\ldots,L.
 \label{eq:groups}
\end{equation}
Using $(\omega_{s_j}^\star)^{\otimes n}$ as the auxiliary state
for all words in each set $\mathcal B_{n,j}$ yields the following converse exponent.

\begin{theorem}[Converse]\label{thm:sp}
For $R>R_\infty(\Gamma)$ and $\Gamma\ge c_{\min}$,
\begin{equation}
 \Emax(R,\Gamma)\le \Eavg(R,\Gamma) \le \Esp(R,\Gamma),
 \label{eq:converse}
\end{equation}
where the \textit{cost-constrained sphere-packing exponent} is
\begin{equation}
 \Esp(R,\Gamma)\triangleq\sup_{0<s<1}
 \tfrac{1-s}{s}\bigl(\CA(\Gamma)-R\bigr).
 \label{eq:sp}
\end{equation}
For $0<R<R_\infty(\Gamma)$, the sphere-packing exponent
is infinite.
\end{theorem}
\begin{IEEEproof}[Proof outline]
Fix $\varepsilon>0$ and consider an average-cost code $\Cc$
with $\Msf=\lceil e^{nR}\rceil$. For $\x\in\mathcal B_{n,j}$,
\eqref{eq:grid-a} and~\eqref{eq:sp} give
$a_{\x}(s_j)\le\Esp(R,\Gamma)+\varepsilon$.
Since each group shares an auxiliary state and $\sum_m\Pi_m=\Id$,
its contribution to the average type-II error is at most $1/\Msf$.
Therefore, by~\eqref{eq:grid-b}, the weighted contribution of all groups is
at most $Le^{n(R-\delta)}/\Msf\le Le^{-n\delta}$.

We apply~\eqref{eq:test} and sum over messages $m$ and codewords
$\x\in\mathcal B_n$ with weights $p(\x|m)/\Msf$.
Using the above bounds and $\Pr\{\X\in\mathcal B_n\}\ge\gamma_n$,
we obtain
\begin{equation}
 \Pe(\Cc) \ge e^{-n\left(\Esp(R,\Gamma)+\varepsilon\right)}
 \left(\frac{\gamma_n}{2}e^{-\frac12\sqrt{nV_\varepsilon}}
       -Le^{-n\delta}\right),
\end{equation}
where $V_\varepsilon$ is a finite upper bound on the single-letter
derivatives $\left.\partial_t^2\psi_x(t,\omega_s^\star)\right|_{t=s}$
over all $x\in\Xc$ and grid points $s\in\Sc$.

Since $L$, $V_\varepsilon$, and $\delta$ are independent of $n$
and $\log\gamma_n=o(n)$,
the term in parentheses is positive for all sufficiently large $n$
and has a vanishing exponential rate.
Therefore, it follows that $\Eavg(R,\Gamma)\le\Esp(R,\Gamma)+\varepsilon$, and letting $\varepsilon\downarrow0$ yields~\eqref{eq:converse}.

The complete proof is given in Appendix~\ref{app:sp}.
\end{IEEEproof}

\newpage
\section{Discussion}\label{sec:discussion}
Theorems~\ref{thm:rc-exponent} and \ref{thm:sp} give, for any $R>R_\infty(\Gamma)$, $\Gamma\ge c_{\min}$:
\begin{equation}
 \Er(R,\Gamma)\le\Emax(R,\Gamma)\le\Eavg(R,\Gamma)\le\Esp(R,\Gamma),
 \label{eq:sandwich}
\end{equation}
where, by~\eqref{eq:Er-def} and~\eqref{eq:sp},
\begin{align}
 \Er(R,\Gamma)&=\sup_{\frac12\le s<1}\tfrac{1-s}{s}\bigl(\CA(\Gamma)-R\bigr),\\
 \Esp(R,\Gamma)&=\sup_{0<s<1}\tfrac{1-s}{s}\bigl(\CA(\Gamma)-R\bigr).
\end{align}
The bounds differ only in the range of $s$. In particular, for $R\ge\CA[1/2](\Gamma)$, monotonicity of $\CA(\Gamma)$ rules out positive values for $s<1/2$. Since the objective tends to zero
as $s\uparrow1$, all four exponents
agree and are positive, at least, for rates $R$ satisfying
\begin{align}
\CA[1/2](\Gamma) \leq R<\lim_{s\uparrow1}\CA(\Gamma)=C(\Gamma).
\end{align}

\subsection{Connection with constant-composition codes}
The bounds in~\eqref{eq:sandwich} can also be recovered by first
fixing the composition of the codewords and then optimizing over all feasible compositions satisfying the cost constraint.

A code has \emph{constant composition}  $P_n$ if every codeword
has empirical distribution $P_n$. All codewords then have cost
$\bar c(P_n)$, so both cost constraints reduce to $P_n\in\Pc_\Gamma$.
Let $\omega$ be the Augustin mean of order $s$ for $P_n$.
As in the classical case~\cite[Eq.~(42)]{costsp}, additivity
gives the same divergence for every codeword $\x$,
\begin{align}
 D_s(\brho_{\x}\|\omega^{\otimes n})
 &=n\sum\nolimits_x P_n(x)D_s(\rho_x\|\omega)
 =n\IA(P_n).
 \label{eq:cc-mean}
\end{align}

For a sequence of types $P_n\to P$, let
$E^{\mathrm{cc}}(R,\{P_n\})$ denote the exponent
in~\eqref{eq:operational-exponent} with the cost constraint
replaced by the requirement that every codeword have type $P_n$.
For $P\in\Pc_\Gamma$ and $R>R_\infty(\Gamma)$, the random-coding
bound of Cheng and Liu~\cite[Th.~4.3]{packing} and the sphere-packing
bound of Dalai and Winter~\cite[Th.~1]{dw} give
\begin{equation}
 \Er^{\mathrm{cc}}(R,P)\,\le\, E^{\mathrm{cc}}(R,\{P_n\})
 \,\le\,\Esp^{\mathrm{cc}}(R-\varepsilon,P),
 \label{eq:cc-sandwich}
\end{equation}
for every $0<\varepsilon<R$ and where
\begin{align}
 \Er^{\mathrm{cc}}(R,P)
 &=\sup_{\frac12\le s<1}\frac{1-s}{s}\bigl(\IA(P)-R\bigr),
 \label{eq:cc-rc}\\
 \Esp^{\mathrm{cc}}(R,P)
 &=\sup_{0<s<1}\frac{1-s}{s}\bigl(\IA(P)-R\bigr).
 \label{eq:cc-sp}
\end{align}
Every $P\in\Pc_\Gamma$ can be approximated by feasible types
$P_n\in\Pc_\Gamma$. Indeed, rounding each $nP(x)$ down and
assigning the remaining occurrences to a symbol of minimum cost
gives $\bar c(P_n)\le\bar c(P)$. Since $\Pc_\Gamma$ is independent
of $s$, we can interchange the suprema over $P$ and $s$ in
the optimizations. Then,
\begin{align}
 \sup_{P\in\Pc_\Gamma}\Er^{\mathrm{cc}}(R,P)&=\Er(R,\Gamma),
 \label{eq:cc-opt-rc}\\
 \sup_{P\in\Pc_\Gamma}\Esp^{\mathrm{cc}}(R,P)&=\Esp(R,\Gamma).
 \label{eq:cc-opt-sp}
\end{align}
Achievability in~\eqref{eq:sandwich} thus follows directly from
\eqref{eq:cc-sandwich} and~\eqref{eq:cc-opt-rc}.
For the converse, recall that $\Pr\{\X\in\mathcal B_n\}\ge\gamma_n$
under either cost constraint. Since there are at most
$(n+1)^{|\Xc|}$ types, some type class in $\mathcal B_n$
has probability at least $\gamma_n/(n+1)^{|\Xc|}$.
A standard expurgation argument then allows us to extract
a constant-composition subcode with rate loss $O(\log n/n)$
and maximal error probability at most a polynomial factor
times $\Pe(\Cc)$.
Since every codeword in the subcode has cost at most
$\Gamma+1/n$, every limit point $P$ of the corresponding
sequence of compositions belongs to $\Pc_\Gamma$.
Applying~\cite[Th.~1]{dw} along a subsequence converging
to $P$ and using~\eqref{eq:cc-opt-sp} gives
$\Eavg(R,\Gamma)\le\Esp^{\mathrm{cc}}(R-\varepsilon,P)
\le\Esp(R-\varepsilon,\Gamma)$.
Then,  by continuity of $\Esp(R,\Gamma)$
for $R>R_\infty(\Gamma)$, letting $\varepsilon\downarrow0$ yields the upper bound in~\eqref{eq:sandwich}.

In our approach, the optimality conditions for $\CA(\Gamma)$ in
Proposition~\ref{prop:optimality} allow us to derive both bounds without constant-composition arguments,
and establish the converse directly under the average cost constraint, even for stochastic encoders.

\begin{figure}[!t]
 \centering
 \includegraphics[width=\linewidth]{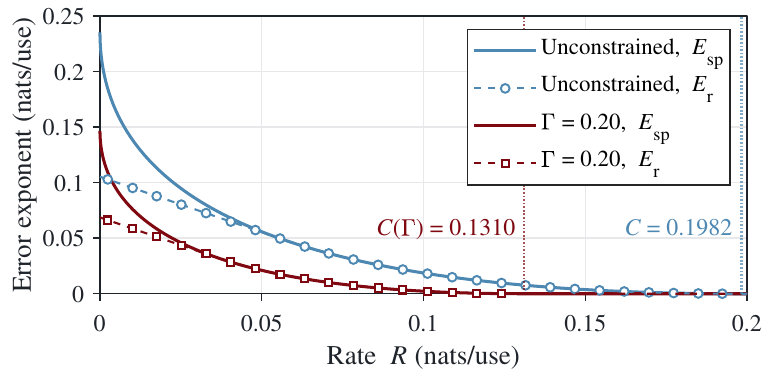}
 \caption{Sphere-packing (solid) and random-coding (dashed with
 markers) bounds for~\eqref{eq:binary-channel} without a cost
 constraint and with $\Gamma=0.20$. Vertical dotted lines mark
 the corresponding capacities.}
 \label{fig:cost-exponents}
\end{figure}

\subsection{Numerical example}
Consider the binary channel with $c(x)=x$ and output states
\begin{equation}
 \rho_0=\begin{pmatrix}0.9&0\\0&0.1\end{pmatrix},\qquad
 \rho_1=\begin{pmatrix}0.5&0.4\\0.4&0.5\end{pmatrix}.
 \label{eq:binary-channel}
\end{equation}
The Hadamard unitary interchanges the two states, so $\IA(P)$
is symmetric about $P(1)=1/2$. By concavity, the input law with
$p\triangleq P_s^\star(1)=\min\{\Gamma,1/2\}$ is optimal for every
$0<s<1$. Both states have full rank, so taking $\omega=\frac12 \Id$
in~\eqref{eq:aug} gives $R_\infty(\Gamma)=0$.

For $0<s<1$, computing $\CA(\Gamma)$ reduces to solve a scalar minimization. Specifically, $\CA(\Gamma)$ can be evaluated as
\begin{align}
\!-\frac{s}{1-s}\log\min_{\eta\ge0}
 \Tr\!\left[\left((1\!-\!p)e^{-\eta p}\rho_0^s
              +pe^{\eta(1-p)}\rho_1^s\right)^{\frac1s}\right].
 \label{eq:binary-capacity}
\end{align}
Indeed, H\"older's and Jensen's inequalities imply that the trace is bounded below by $e^{-\frac{1-s}{s}\CA(\Gamma)}$.
By~\eqref{eq:rc-center}, this bound is attained at $\eta=(1-s)\lambda_s^\star$, and therefore~\eqref{eq:binary-capacity} equals $\CA(\Gamma)$.

Figure~\ref{fig:cost-exponents} shows the random-coding and
sphere-packing exponents in~\eqref{eq:sandwich} as functions of the
rate $R$, both without a cost constraint and with $\Gamma=0.20$.
In both cases, the bounds differ at low rates, coincide at higher
rates, and vanish at capacity. We observe that, as expected, imposing the constraint
reduces both the error exponents and the channel capacity.


\newpage
\appendices

\section{Proof of Proposition~\ref{prop:optimality}}\label{app:optimality}
Write $\IA(P,\omega)\triangleq\sum_xP(x)D_s(\rho_x\|\omega)$.
For $\omega\succ0$, this function is continuous and affine in $P$
and convex in $\omega$ by operator concavity of the power $1-s$
and convexity of $-\log$. Since $\Pc_\Gamma$ is compact and
convex, Sion's theorem~\cite{sion} gives
\begin{align}
 \max_{P\in\Pc_\Gamma}\inf_{\omega\succ0}\IA(P,\omega)
 &=\inf_{\omega\succ0}\max_{P\in\Pc_\Gamma}\IA(P,\omega).
 \label{eq:full-rank-minimax}
\end{align}
Both infima are unchanged if we allow all states. Indeed, for
$\omega_t=(1-t)\omega+t\Id/d$ and $0<t<1$, operator monotonicity gives
$\omega_t^{1-s}\succeq(1-t)^{1-s}\omega^{1-s}$, whence
$\IA(P,\omega_t)\le\IA(P,\omega)-\log(1-t)$ uniformly in $P$.
The infima over all states are attained by lower semicontinuity
and compactness. The maximum on the left is attained since
$\IA(P)$ is an infimum of continuous affine functions of $P$.
Thus
\begin{align}
 \CA(\Gamma)&=\min_\omega\max_{P\in\Pc_\Gamma}\IA(P,\omega).
 \label{eq:minimax}
\end{align}
\subsubsection*{Optimality conditions}
Every input symbol has positive probability under some feasible
law, using the restricted alphabet when $\Gamma=c_{\min}$.
Thus, if any $D_s(\rho_x\|\omega)$ is infinite, so is the inner
maximum in~\eqref{eq:minimax}. Since $\omega=\Id/d$ gives a finite
value, we may restrict the minimization to states for which all
these divergences are finite.
For each such $\omega$, the inner maximization is a linear program.
Its dual minimizes $a+\lambda\Gamma$ over
$a\in\mathbb R$ and $\lambda\ge0$ subject to
$a+\lambda c(x)\ge D_s(\rho_x\|\omega)$ for all $x$. Then, by strong
duality, 
\begin{align}
 \CA(\Gamma)&=\min_{\omega,\,\lambda\ge0}\max_{x\in\Xc}
 \Bigl\{D_s(\rho_x\|\omega)-\lambda\bigl(c(x)-\Gamma\bigr)\Bigr\}.
 \label{eq:radius}
\end{align}
Take a minimizing state $\omega_s^\star$ in~\eqref{eq:minimax}
and an optimal dual multiplier $\lambda_s^\star$. Then
\eqref{eq:kkt} holds.
Note that averaging \eqref{eq:kkt} over any maximizing
$P_s^\star$ gives
\begin{align}
 \CA(\Gamma)&\le\CA(\Gamma)+\lambda_s^\star
       \bigl(\bar{c}(P_s^\star)-\Gamma\bigr)\le\CA(\Gamma),
\end{align}
where the last inequality follows from $\lambda_s^\star\ge0$
and the feasibility of $P_s^\star$.
Equality throughout shows that $\omega_s^\star$ is an Augustin mean
for every such $P_s^\star$, that~\eqref{eq:kkt} holds with equality
on its support, and that~\eqref{eq:slack} holds.
\subsubsection*{Fixed-point identity}
Let $\omega$ be an Augustin mean for $P$ and 
\begin{align}
 \Omega_s&\triangleq\sum\nolimits_x P(x)e^{(1-s)D_s(\rho_x\|\omega)}\rho_x^s.
\end{align}
Since $\IA(P)\le\log d$, all divergences in the sum
are finite on the support of $P$.

To establish the fixed-point identity~\eqref{eq:aug-fixed-point},
we first show that
\begin{align}
 \Tr\bigl[\Omega_s\nu^{1-s}\bigr]&\le\Tr\bigl[\Omega_s\omega^{1-s}\bigr]=1
 \label{eq:aug-support}
\end{align}
for every state $\nu$. Indeed, let $\omega_t=(1-t)\omega+t\nu$.
By optimality of $\omega$ and operator concavity of the power
$1-s$, for $0<t<1$,
\begin{align}
 0&\ge\sum_xP(x)\log
 \frac{\Tr[\rho_x^s\omega_t^{1-s}]}
      {\Tr[\rho_x^s\omega^{1-s}]}\\
 &\ge\sum_xP(x)\log\left(
 1-t+t\frac{\Tr[\rho_x^s\nu^{1-s}]}
              {\Tr[\rho_x^s\omega^{1-s}]}\right).
\end{align}
Dividing by $t$ and letting $t\downarrow0$
gives~\eqref{eq:aug-support}.

By H\"older's inequality and its equality condition,
\begin{align}
 \max_\nu\Tr\bigl[\Omega_s\nu^{1-s}\bigr]
 &=\bigl(\Tr\bigl[\Omega_s^{\frac1s}\bigr]\bigr)^s,
\end{align}
with unique maximizer $\nu=\Omega_s^{\frac1s}/\Tr[\Omega_s^{\frac1s}]$.
Thus~\eqref{eq:aug-support} implies $\omega^s=\Omega_s$.
In particular, taking $P=P_s^\star$ and $\omega=\omega_s^\star$
gives~\eqref{eq:aug-fixed-point}.

\subsubsection*{Uniqueness}
Suppose that $\nu$ is also an Augustin mean for $P$.
Since $\omega$ and $\nu$ attain the same minimum, Jensen's
inequality and the fixed-point identity give
\begin{align}
 0\,=\,\sum\nolimits_x\!P(x)\log
 \frac{\Tr[\rho_x^s\nu^{1-s}]}
      {\Tr[\rho_x^s\omega^{1-s}]}
 \,\le\,\log\Tr\bigl[\omega^s\nu^{1-s}\bigr].
\end{align}
Since $\log\Tr[\omega^s\nu^{1-s}]=-(1-s)D_s(\omega\|\nu)\le0$,
equality must hold throughout. Hence $D_s(\omega\|\nu)=0$,
which implies $\omega=\nu$.

\subsubsection*{Continuity}

By~\eqref{eq:full-rank-minimax}, $\CA(\Gamma)$ is upper
semicontinuous in $s$ since for each $\omega\!\succ\!0$ the maximum over
$\Pc_\Gamma$ is continuous in~$s$.

Let $s_j\to s\in(0,1)$. By compactness of the state space,
the sequence $\{\omega_{s_j}^\star\}$ admits a convergent
subsequence. Choose any such subsequence and denote its limit
by $\nu$. We retain the index $j$ for this subsequence and
show that $\nu=\omega_s^\star$.

Keep $P_s^\star$ fixed. Since it is feasible at every order,
\eqref{eq:minimax} gives
$\IA[s_j](P_s^\star,\omega_{s_j}^\star)\le\CA[s_j](\Gamma)$.
By joint lower semicontinuity in the order and the state,
\begin{align}
 \CA(\Gamma)&\le\IA(P_s^\star,\nu)\\
 &\le\liminf\nolimits_j\IA[s_j](P_s^\star,\omega_{s_j}^\star)\\
 &\le\limsup\nolimits_j\CA[s_j](\Gamma)\,\le\,\CA(\Gamma).
\end{align}
Thus $\nu$ is an Augustin mean for $P_s^\star$ and, by uniqueness,
$\nu=\omega_s^\star$. Since every convergent subsequence has this
same limit, compactness implies that the full sequence converges
to $\omega_s^\star$.

\section{Converse Proofs}\label{app:converse}
\begingroup
\renewcommand{\thesubsection}{\mbox{\thesection-\arabic{subsection}}}
\renewcommand{\thesubsectiondis}{\arabic{subsection}.}

\subsection{Proof of Lemma~\ref{lem:test}}\label{app:test}
Fix $0<s<1$ and absorb the error weights into
$A\triangleq e^{a(s)}\rho$ and $B\triangleq e^{b(s)}\omega$.
Let $f(t)\triangleq\Tr[A^tB^{1-t}]$ for $0<t<1$.
By~\eqref{eq:test-ab},
\begin{align}
 \log f(t)&=\psi(t)-\psi(s)-(t-s)\psi'(s).
\end{align}
Thus $\log f$ and its first derivative vanish at $s$, so
\begin{align}
 f(s)&=1,\qquad f'(s)=0,\qquad f''(s)=\psi''(s).
 \label{eq:test-normalization}
\end{align}
Choose orthonormal eigenbases satisfying $Au_i=\lambda_i u_i$ and
$Bv_j=\nu_j v_j$. Expanding the trace gives
\begin{align}
 f(t)&=\sum_{i,j}\lambda_i^t\nu_j^{1-t}|u_i^\dagger v_j|^2.
\end{align}
At $t=s$, the summands are nonnegative and sum to $1$. Thus,
\begin{align}
 p_{ij}&\triangleq\lambda_i^s\nu_j^{1-s}|u_i^\dagger v_j|^2
\end{align}
defines a probability distribution on the pairs $(i,j)$.
Consider the random variable $Z=\log(\lambda_i/\nu_j)$ under
this distribution. It is well defined since pairs with a zero
eigenvalue have probability zero. Differentiating the sum for $f(t)$ at $t=s$ and using~\eqref{eq:test-normalization},
we obtain
\begin{align}
 \E[Z]&=f'(s)=0,\qquad \E[Z^2]=f''(s)=\psi''(s).
 \label{eq:test-variance}
\end{align}

We now expand both errors in~\eqref{eq:test-errors} in the same eigenbases.
Let $\bar\Pi=\Id-\Pi$. Since $\bar\Pi^2\preceq\bar\Pi$ and
$\Pi^2\preceq\Pi$, we have
\begin{align}
 \alpha e^{a(s)}&\ge\Tr[A\bar\Pi^2]
 =\sum_{i,j}\lambda_i|u_i^\dagger\bar\Pi v_j|^2,\\
 \beta e^{b(s)}&\ge\Tr[B\Pi^2]
 =\sum_{i,j}\nu_j|u_i^\dagger\Pi v_j|^2.
\end{align}
Since $u_i^\dagger\bar\Pi v_j+u_i^\dagger\Pi v_j=u_i^\dagger v_j$,
 $|x+y|^2\le2(|x|^2+|y|^2)$ gives
\begin{align}
 \alpha e^{a(s)}+\beta e^{b(s)}
 &\ge\frac12\sum_{i,j}\min\{\lambda_i,\nu_j\}|u_i^\dagger v_j|^2\\
 &=\tfrac12\E\bigl[\min\bigl\{e^{(1-s)Z},e^{-sZ}\bigr\}\bigr], \label{eq:test-pairs}
\end{align}
where the second step follows from the definition of $p_{ij}$
and
\begin{align}
 \min\{\lambda_i,\nu_j\}
 &=\lambda_i^s\nu_j^{1-s}\min\bigl\{e^{(1-s)Z},e^{-sZ}\bigr\}
\end{align}
for every pair $(i,j)$ with $p_{ij}>0$. All other pairs contribute
zero to the sum.

Using that $\min\bigl\{e^{(1-s)Z},e^{-sZ}\bigr\} =e^{(\frac12-s)Z-\frac12|Z|}$, we obtain
\begin{align}
 \alpha e^{a(s)}+\beta e^{b(s)}
 &\ge\tfrac12\E\Bigl[e^{(\frac12-s)Z-\frac12|Z|}\Bigr]\\
 &\ge\tfrac12\exp\!\left\{-\tfrac12\E[|Z|]\right\}\\
 &\ge\tfrac12\exp\!\left\{-\tfrac12\sqrt{\psi''(s)}\right\}.
\end{align}
The second inequality follows from Jensen's inequality
and $\E[Z]=0$. The last inequality follows from
Cauchy--Schwarz, since
$\E[|Z|]\le\sqrt{\E[Z^2]}=\sqrt{\psi''(s)}$
by~\eqref{eq:test-variance}.
This proves~\eqref{eq:test}.

\subsection{Proof of Lemma~\ref{lem:grid}}\label{app:grid}
Fix $R>R_\infty(\Gamma)$ and $\varepsilon>0$. By~\eqref{eq:threshold},
we choose $0<s_1<1$ such that $\CA[s_1](\Gamma)<R$.
Next, choose $\delta>0$ sufficiently small such that
\begin{align}
 \CA[s_1](\Gamma)&<R-\delta,\qquad
 \frac{1-s_1}{s_1}\,2\delta\le\frac{\varepsilon}{2}.
 \label{eq:grid-low}
\end{align}
Finally, choose $s_L\in(s_1,1)$ sufficiently close to one such that
\begin{align}
 \frac{1-s_L}{s_L}R&\le\frac{\varepsilon}{2}.
 \label{eq:grid-high}
\end{align}
Recall $\psi_x(t,\omega)=\log\Tr[\rho_x^t\omega^{1-t}]$.
By the definition of $b_x(s)$,
\begin{align}
 b_x(s)&=s\left.\frac{\partial}{\partial t}\psi_x(t,\omega_s^\star)
 \right|_{t=s}\!-\,\psi_x(s,\omega_s^\star).
 \label{eq:cont}
\end{align}
By Proposition~\ref{prop:optimality}, $\omega_s^\star$ is continuous
in $s$ and~\eqref{eq:kkt} ensures that the trace in $\psi_x$
is positive. The functions $z^t$ and $z^t\log z$, both defined
to be zero at $z=0$, are jointly continuous for $z\in[0,1]$ and $t>0$.
Thus each $b_x$ is uniformly continuous on $[s_1,s_L]$.
Since $\Xc$ is finite, this continuity is uniform over all $x\in\Xc$,
and we can choose a common grid
$\Sc=\{s_1<\cdots<s_L\}$, independent of $n$, such that
\begin{align}
 |b_x(s_{j+1})-b_x(s_j)|&\le\delta
 \quad\text{for all } x\in\Xc,\ 1\le j<L.
 \label{eq:grid-spacing}
\end{align}
Moreover, the same bound holds for $b_{\x}$ by averaging.

Since the grid is finite, for all sufficiently large $n$ we have
\begin{align}
 \max_{s\in\Sc}\frac{1-s}{s}\frac{\lambda_s^\star}{n}
 \,&\le\,\frac{\varepsilon}{2}.
 \label{eq:grid-cost}
\end{align}
Nonnegativity of $a_{\x}(s)$ and~\eqref{eq:ax} give
\begin{align}
 b_{\x}(s)&\le\CA(\Gamma)
 +\lambda_s^\star\bigl(c_n(\x)-\Gamma\bigr).
\end{align}
For every $\x\in\mathcal B_n$,
$c_n(\x)-\Gamma\le1/n$ by~\eqref{eq:sp-words}.
Thus, taking $s=s_1$ and using $\lambda_{s_1}^\star\ge0$,
\begin{align}
 b_{\x}(s_1)&\le\CA[s_1](\Gamma)
 +\frac{\lambda_{s_1}^\star}{n}<R-\delta,
\end{align}
where the last inequality holds for all sufficiently large $n$
by~\eqref{eq:grid-low}.
Consequently, at least one order in $\Sc$ satisfies~\eqref{eq:grid-b}.
Choose $s_j$ to be the largest such order.

If $j<L$, maximality alone, without any monotonicity assumption
on $b_{\x}$, gives $b_{\x}(s_{j+1})>R-\delta$, and therefore
$b_{\x}(s_j)>R-2\delta$ by~\eqref{eq:grid-spacing}. Hence
\begin{align}
 \frac{1-s_j}{s_j}\bigl(R-b_{\x}(s_j)\bigr)
 \,&\le\,\frac{1-s_1}{s_1}\,2\delta\,\le\,\frac{\varepsilon}{2}.
\label{eq:grid-bound1}
\end{align}
For $j=L$, the same bound follows from $b_{\x}(s_L)\ge0$
and~\eqref{eq:grid-high}. In either case, by~\eqref{eq:ax}
and~\eqref{eq:sp-words},
\begin{align}
 a_{\x}(s_j)&\le\frac{1-s_j}{s_j}
 \left(\CA[s_j](\Gamma)-b_{\x}(s_j)+\frac{\lambda_{s_j}^\star}{n}\right)\\
 &\le\frac{1-s_j}{s_j}\bigl(\CA[s_j](\Gamma)-R\bigr)+\varepsilon,
 \label{eq:grid-bound2}
\end{align}
where the last inequality follows by using the preceding estimates~\eqref{eq:grid-cost} and~\eqref{eq:grid-bound1}.
This proves~\eqref{eq:grid-a}.

\subsection{Proof of Theorem~\ref{thm:sp}}\label{app:sp}
Fix $R>R_\infty(\Gamma)$ and $\varepsilon>0$. Choose $\delta$
and $\Sc=\{s_1,\ldots,s_L\}$ as in Lemma~\ref{lem:grid}.
For all sufficiently large $n$, partition $\mathcal B_n$ as
in~\eqref{eq:groups}. By~\eqref{eq:grid-a} and~\eqref{eq:sp},
\begin{align}
 a_{\x}(s_j)&\le\Esp(R,\Gamma)+\varepsilon,
 \qquad \x\in\mathcal B_{n,j}.
 \label{eq:group-exponents}
\end{align}

Consider any average-cost code $\Cc$ with $\Msf=\lceil e^{nR}\rceil$. Let $M$ and $\hat{M}$ denote the transmitted and decoded messages, respectively. For each
$\x\in\mathcal B_{n,j}$, we test $\brho_{\x}$ against
$(\omega_{s_j}^\star)^{\otimes n}$ using $\Pi_m$. The type-I error
is the conditional decoding error given $M=m$ and $\X=\x$.
Since the auxiliary state $(\omega_{s_j}^\star)^{\otimes n}$ is common to the group, its contribution
to the average type-II error satisfies
\begin{align}
 \frac1{\Msf}\sum_{m=1}^{\Msf}\sum_{\x\in\mathcal B_{n,j}}
 &p(\x|m)\Tr[(\omega_{s_j}^\star)^{\otimes n}\Pi_m]\notag\\
 &\quad\le\frac1{\Msf}\Tr\left[(\omega_{s_j}^\star)^{\otimes n}\sum_m\Pi_m\right]
 =\frac1{\Msf},
 \label{eq:group-beta}
\end{align}
where we used $\sum_{\x\in\mathcal B_{n,j}}p(\x|m)\le1$ for each
$m$. By~\eqref{eq:grid-b}, the weight $e^{nb_{\x}(s_j)}$ is at
most $e^{n(R-\delta)}$. Since $\Msf =\lceil e^{nR}\rceil \geq e^{nR}$, the total weighted contribution of the $L$ groups is at most
\begin{align}
\frac{Le^{n(R-\delta)}}{\Msf} \le Le^{-n\delta}.
\end{align}

For $\x\in\mathcal B_{n,j}$, the product structure of the two states
gives $\psi(t)=\sum_{i=1}^n\psi_{x_i}(t,\omega_{s_j}^\star)$
in~\eqref{eq:test-psi}. Thus, by~\eqref{eq:test-ab}
and~\eqref{eq:codeword-ab}, the exponents in~\eqref{eq:test} are
$a(s_j)=na_{\x}(s_j)$ and $b(s_j)=nb_{\x}(s_j)$.
Moreover, $\psi''(s_j)\le nV_\varepsilon$, where
\begin{align}
 V_\varepsilon&\triangleq\max_{x\in\Xc,\,s\in\Sc}
 \left.\frac{\partial^2}{\partial t^2}\psi_x(t,\omega_s^\star)
 \right|_{t=s}<\infty.
 \label{eq:grid-variance}
\end{align}
Finiteness follows from~\eqref{eq:kkt} and the finiteness of
$\Xc$ and $\Sc$. Applying~\eqref{eq:test} at $s=s_j$ with the
errors in~\eqref{eq:test-errors} and using~\eqref{eq:grid-b}, \eqref{eq:group-exponents}, and~\eqref{eq:grid-variance}, we obtain
\begin{align}
 \tfrac12 e^{-\frac12\sqrt{nV_\varepsilon}}
 &\le e^{n\left(\Esp(R,\Gamma)+\varepsilon\right)}
       \Tr\bigl[\brho_{\x}(\Id-\Pi_m)\bigr]\notag\\
 &\quad+e^{n(R-\delta)}
       \Tr\bigl[(\omega_{s_j}^\star)^{\otimes n}\Pi_m\bigr].
 \label{eq:product-test}
\end{align}
Multiply~\eqref{eq:product-test} by $p(\x|m)/\Msf$ and sum over
messages, codewords in $\mathcal B_{n,j}$, and groups. Since
the groups partition $\mathcal B_n$, using~\eqref{eq:group-beta}
yields
\begin{align}
\!&\tfrac12 e^{-\frac12\sqrt{nV_\varepsilon}}\Pr\{\X\in\mathcal B_n\}\notag\\
 &\ \le e^{n[\Esp(R,\Gamma)+\varepsilon]}
 \Pr\{\hat{M}\ne M,\ \X\in\mathcal B_n\}+Le^{-n\delta}.
 \label{eq:group-average}
\end{align}
Apply Markov's inequality to $c_n(\X)-c_{\min}$ and
use~\eqref{eq:average-cost}, then
\begin{align}
 \Pr\{\X\in\mathcal B_n\}
 \,&\ge\, 1-\frac{\Gamma-c_{\min}}{\Gamma-c_{\min}+1/n}\,=\,\gamma_n.
 \label{eq:mass}
\end{align}
Since $\Pr\{\hat{M}\!\ne\! M,\, \X\!\in\!\mathcal B_n\}\le \Pr\{\hat{M}\!\ne\! M\} = \Pe(\Cc)$, using~\eqref{eq:group-average}, and since $\Pr\{\X\in\mathcal B_n\}\ge \gamma_n$ in \eqref{eq:mass}, we obtain
\begin{align}
 \Pe(\Cc)\,&\ge\, e^{-n\left(\Esp(R,\Gamma)+\varepsilon\right)}
 \left(\frac{\gamma_n}{2}e^{-\frac12\sqrt{nV_\varepsilon}}
       -Le^{-n\delta}\right).
 \label{eq:code-average}
\end{align}
For fixed $\varepsilon$, the constants $L$, $V_\varepsilon$ and
$\delta$ are independent of $n$. Since $\log\gamma_n=o(n)$, the first
term in parentheses is $e^{-o(n)}$, whereas the second decays
exponentially. The difference in parentheses is therefore positive for all
sufficiently large $n$ and has vanishing exponential rate.
Moreover, the bound is uniform over all average-cost codes.

Taking the infimum over these codes and using~\eqref{eq:operational-exponent}
gives $\Eavg(R,\Gamma)\le\Esp(R,\Gamma)+\varepsilon$.
Then, letting $\varepsilon\downarrow0$ and using~\eqref{eq:inclusion}
yields~\eqref{eq:converse}.
Finally, for $0<R<R_\infty(\Gamma)$, since
$\lim_{s\downarrow0}\CA(\Gamma)=R_\infty(\Gamma)>R$,
the objective in~\eqref{eq:sp} diverges to infinity and $\Esp(R,\Gamma)=\infty$.

\endgroup

\newpage
\section*{Acknowledgment}
The author used OpenAI Codex (GPT-6.3 Astra) to assist with the development and exposition of the
mathematical arguments in Sections~\ref{sec:capacity}--\ref{sec:sp}. The numerical results in Figure~\ref{fig:cost-exponents} were
obtained using MATLAB programming environment.

\bibliographystyle{IEEEtran}
\bibliography{cost-constrained-exponent}
\end{document}